\documentclass[aps,pra,10pt,twocolumn,groupedaddress,floatfix,nofootinbib]{revtex4-2}
\usepackage[T1]{fontenc}
\usepackage{amsmath,amssymb,graphicx,booktabs,microtype}
\usepackage[colorlinks=true,linkcolor=blue,citecolor=blue,urlcolor=blue]{hyperref}
\hypersetup{pdftitle={How detector backaction changes charge predictability in a monitored fermion chain},pdfauthor={R. Eryigit}}
\graphicspath{{figs/}}
\newcommand{\ket}[1]{|#1\rangle}
\newcommand{\bra}[1]{\langle#1|}
\newcommand{\Tr}{\operatorname{Tr}}
\newcommand{\Var}{\operatorname{Var}}
\newcommand{\V}{V_A}
\newcommand{\starang}{\theta_*}
\newcommand{\Iret}{I_{\rm ret}}
\newcommand{\Ictl}{I_{\rm ctl}}
\newcommand{\Iout}{I_{\rm out}}
\newcommand{\fout}{f_{\rm out}}
\begin{document}
\title{How detector backaction changes charge predictability\texorpdfstring{\\}{ }in a monitored fermion chain}
\author{R.~Eryigit}
\email{resul@ibu.edu.tr}
\affiliation{Department of Physics, Bolu Abant Izzet Baysal University, Bolu, 14020, Türkiye}
\begin{abstract}
When a detector remains coupled to the system after readout, its post-measurement state can influence the subsequent dynamics of the measured observable. This makes it difficult to distinguish improvements in predictability arising from more informative measurements from those arising from measurement backaction. We investigate this distinction in a half-filled spinless-fermion chain monitored stroboscopically by local qubits, using the measurement record to predict the half-chain charge. We show that, for any externally prescribed occupation history, retaining a measured qubit and resetting it to a fixed readout eigenstate yield identical record probabilities after recoding the outcomes into relative flips. Coherent hopping can break this equivalence. In a six-site chain at strong coupling, retention explains $48\%$ of the half-chain charge variance, compared with $23\%$ under eigenstate reset. We trace most of this difference to a sign-dependent local energy offset induced by the prepared qubit state, which detunes hopping between sites with oppositely polarized qubits. A classical field opposing this offset removes about $95\%$ of the explained-variance gap across four strong-coupling settings of length and hopping and $93$--$95\%$ over a sevenfold change in readout rate, falling smoothly toward weaker coupling, while writing the offset back after reset recovers most of the gap. Starting from identical fermion states confirms that the offset acts by prolonging charge differences rather than improving later reports: retained qubits hold initial charge differences longer than qubits reset once, even without further readouts, whereas cancelling the offset removes this advantage. Finally, repeated eigenstate reset in a known static potential sorts charge, raising the total explained fraction $6.6$ percentage points above field-free retention at both six and eight sites; separating known controls from outcomes eliminates this lead, and under the same potential retention leads on both measures. More broadly, benchmarking monitoring protocols or decoders that alter system dynamics requires separating outcome-added information from ensemble fluctuations and known controls, rather than relying on raw predictability scores alone.
\end{abstract}
\maketitle

\section{Introduction}\label{sec:intro}

Extracting information from a quantum system through a coupled detector inevitably perturbs its subsequent dynamics~\cite{Gurvitz1997,Korotkov1999,Clerk2010}. On quantum processors with mid-circuit readout and reset~\cite{Magnard2018,Pino2021,Corcoles2021}, post-measurement ancilla handling is an explicit choice: after readout, an ancilla can be kept in its projected state or reset. Because similar hardware now probes measurement-induced many-body phases~\cite{Noel2022,Koh2023,Hoke2023}, it matters when that choice alters the physics rather than merely relabeling the record.

In syndrome extraction~\cite{Geher2025}, and in scrambling circuits where subsequent Haar-random unitaries absorb known flips~\cite{Zhang2026}, omitting reset reduces to classical frame tracking. In a lattice with a fixed Hamiltonian, however, flipping a coupled ancilla reverses the sign of a physical interaction, leaving the dynamical perturbation intact under any relabeling. Doggen \emph{et al.} showed that retained ancillas can blockade transport via an energy-conserving bound state---a quantum Zeno valve~\cite{Doggen2023,Doggen2024}---whereas other ancilla-monitored chain studies reset every detector after readout~\cite{Doggen2022,Poepperl2024} or focus on entanglement dynamics~\cite{VanRegemortel2021,Malakar2024}. More broadly, monitored dynamics depend sensitively on detector coupling, efficiency, and memory~\cite{Carisch2024,Nehra2025,Chiriaco2023}: in repeated-interaction models, fresh versus memory-bearing ancillas yield distinct reduced dynamics~\cite{Scarani2002,Ciccarello2013,Ciccarello2022}, while sequential outcome correlations can enhance parameter estimation~\cite{Burgarth2015}.

\begin{figure*}[t]
\centering
\includegraphics{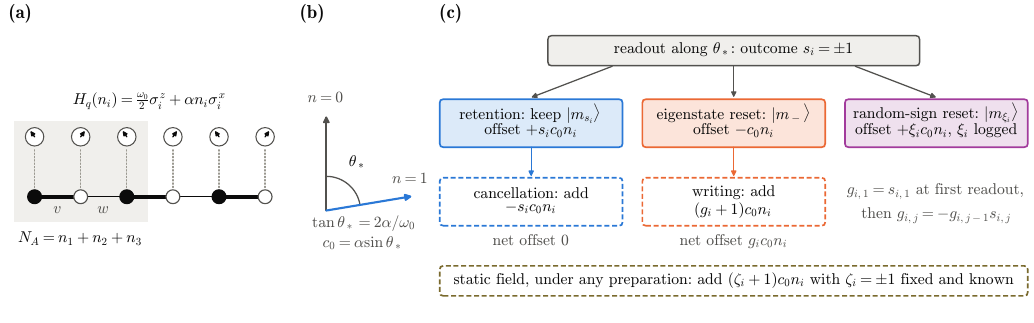}
\caption{Chain, detectors, and protocols.
(a)~Half-filled chain with one qubit per site, shown for $L=6$; $N_A$ is the charge of the left half.
(b)~An occupied site tilts the precession axis of its qubit by $\starang$. The qubits are read along the tilted axis.
(c)~Each readout is followed by one of three preparations (solid boxes), which fix the site's energy offset. In the writing rule, $j$ counts readouts at site $i$. Classical fields (dashed boxes) can oppose the offset after retention, write it back after eigenstate reset, or apply a known static potential under any preparation. The offsets hold right after a readout; on an empty site the qubit then precesses.
We used AI to refine the presentation of the schematic.}
\label{fig:model}
\end{figure*}

Beyond reshaping many-body entanglement~\cite{LiChenFisher2018,Skinner2019,CaoTilloyDeLuca2019,Alberton2021,Poboiko2023,Fisher2023}, local monitoring sharpens an observer's knowledge of a conserved charge~\cite{Agrawal2022,Barratt2022}, enabling global charge learning~\cite{BarrattLearn2022,GongZhang2026,Agrawal2024} and record-based transport diagnostics~\cite{Aditya2026}. Here we study a fluctuating half-chain charge within a fixed total-particle sector, whose real-time estimation from prior outcomes defines a quantum filtering problem~\cite{Bouten2007}. High predictability can arise for three distinct reasons: accurate reporting, backaction that pins charge so earlier information stays valid, or externally known controls---such as a static potential---that shape the charge beforehand. Disentangling these contributions is subtle: postselection-free predictability metrics~\cite{GarrattAltman2024,McGinley2024} do not separate outcome information from known controls, and unlike comparisons among trajectory unravelings of a fixed master equation~\cite{VovkPichler2022,Kolodrubetz2023,Niederegger2026}, changing detector preparation or applying feedback~\cite{Wiseman1994,WisemanMilburn2009} alters the ensemble charge dynamics itself.

We separate these mechanisms in a half-filled chain of spinless fermions monitored stroboscopically by one ancilla qubit per site. On any prescribed occupation history, retaining a measured qubit and resetting it to a fixed or logged random readout eigenstate yield records of identical likelihood once recoded into relative flips. Coherent hopping breaks this equivalence, roughly doubling the explained fraction of half-chain charge variance under retention relative to eigenstate reset at strong coupling. Going beyond transport blockade by retained ancillas~\cite{Doggen2023,Doggen2024}, we establish three main results:
\begin{enumerate}
\setlength{\itemsep}{1pt}
\item \emph{The detector's energy offset accounts for most of the strong-coupling gap.} Opposing this offset with a classical field removes about $95\%$ of the explained-variance gap between retention and eigenstate reset across four strong-coupling settings and $93$--$95\%$ over a sevenfold change in readout rate, while writing the offset back after reset recovers most of the gap.
\item \emph{The offset acts by preserving charge differences.} Starting from identical fermion states, kept qubits hold initial half-chain charge differences longer than qubits reset once, even without further readouts, whereas cancelling the offset removes this advantage.
\item \emph{Higher explained variance can stem from known controls rather than outcomes.} In a known static potential, repeated eigenstate reset sorts charge and raises the total explained fraction above field-free retention, but this lead disappears once known controls are separated from the measurement outcomes.
\end{enumerate}

The remainder of the paper is organized as follows. Section~\ref{sec:model} defines the model, protocols, and variance decomposition. Section~\ref{sec:setup} establishes the prescribed-history equivalence and shows how hopping breaks it. Sections~\ref{sec:results}--\ref{sec:controls} present our three results: bidirectional offset interventions, common-state persistence, and static-field sorting with the control--outcome split. Section~\ref{sec:discussion} concludes with experimental implications and outlook, while Appendices~\ref{app:matching}--\ref{app:static} collect derivations, numerical methods, and supplementary checks.

\section{Model and measures}\label{sec:model}

\subsection{Chain, detectors, and energy offset}\label{sec:microscopic}
We consider an open chain of $L$ sites at half filling, $N=\sum_i n_i=L/2$, with one ancilla qubit per site [Fig.~\ref{fig:model}(a)]. With $\hbar=1$, the evolution between readouts is generated by
\begin{equation}
 H=-\sum_{b=1}^{L-1}J_b(c_b^\dagger c_{b+1}+c_{b+1}^\dagger c_b)
 +\sum_{i=1}^L\left(\frac{\omega_0}{2}\sigma_i^z+\alpha n_i\sigma_i^x\right),
 \label{eq:H}
\end{equation}
where $c_i$ annihilates a fermion on site $i$, $n_i=c_i^\dagger c_i$, and $\sigma_i^{x,y,z}$ act on qubit~$i$. The hopping $J_b$ is $v$ on odd bonds and $w$ on even bonds. We set $v=1$ and study dimerized ($w=0.5$)~\cite{SSH1979} and uniform ($w=1$) chains. The dimerized chain is our main setting, because its strong and weak bonds let us test how the results depend on the bond at the cut. The uniform chain serves as a check on the first result. Every trajectory starts from the staggered state $\ket{1010\cdots}\otimes\ket{0}^{\otimes L}$ with $\sigma^z\ket0=-\ket0$. Hopping, readout, and all applied fields conserve $N$. The charge of the left half, $N_A=\sum_{i\le L/2}n_i$, therefore changes only through hops across the central bond.

Each qubit senses charge through its precession. On an empty site it precesses about $\sigma^z$ at frequency $\omega_0$. On an occupied site the axis is tilted by $\starang$ and the frequency rises to $\Omega$ [Fig.~\ref{fig:model}(b)], with
\begin{equation}
 \starang=\arctan(2\alpha/\omega_0),\qquad \Omega=\sqrt{\omega_0^2+4\alpha^2}.
 \label{eq:theta}
\end{equation}
We measure the tilted Pauli operator $Z'=\cos\starang\,\sigma^z+\sin\starang\,\sigma^x$, with outcomes $s=\pm1$ and eigenstates $\ket{m_\pm}$. With $X'=-\sin\starang\,\sigma^z+\cos\starang\,\sigma^x$ and offset scale $c_0$, the qubit Hamiltonian on site $i$ is
\begin{equation}
 \begin{split}
 H_{q,i}={}&\frac{\omega_0^2}{2\Omega}Z'_i+c_0n_iZ'_i-\frac{\alpha\omega_0}{\Omega}(1-n_i)X'_i,\\
 c_0={}&\frac{2\alpha^2}{\Omega}=\alpha\sin\starang .
 \end{split}
 \label{eq:rotated}
\end{equation}

Two features of Eq.~\eqref{eq:rotated} matter throughout. First, on an occupied site the last term vanishes and $\ket{m_\pm}$ are stationary. A qubit prepared in either state repeats its sign for as long as the site stays occupied; only an empty site can flip it. This is why we read along this axis: a flip shows that the site has been empty since the last readout. Second, the middle term is an \emph{energy offset}: a qubit prepared in $\ket{m_a}$ shifts the energy of a fermion on its site by $a c_0$. Equal offsets on neighboring sites do not affect a hop between them, whereas opposite offsets detune it by $2c_0$.

Our main setting is strong coupling, $(\alpha,\omega_0)=(1.5,0.5)$, where $c_0=1.48v$ and the detuning $2c_0$ is about three times the largest hopping amplitude. We also use $(1,1)$, where $c_0=0.89v$. Up to a spin rotation and a constant, the coupling is the density--density form studied in Ref.~\cite{Doggen2024} for interacting hard-core bosons.

\subsection{Readout and protocols}\label{sec:protocols}
Readout is stroboscopic. After each time step $\Delta t=0.2$, every qubit is read independently with probability $q=1-e^{-p_x\Delta t}$. Unless stated otherwise $p_x=0.9$, which gives $q=0.165$, or $0.82$ readouts per site per unit time. A readout projects the qubit onto $\ket{m_s}$, and the protocol sets what is prepared next [Fig.~\ref{fig:model}(c) and Table~\ref{tab:protocols}]. \emph{Retention} leaves $\ket{m_s}$ in place. \emph{Eigenstate reset} prepares $\ket{m_-}$ whatever the outcome. \emph{Random-sign reset} prepares $\ket{m_\xi}$ with a fair random sign $\xi$ that is logged. Qubits that have not been read stay coupled in every protocol, so we keep all qubits in the simulated conditional state~\cite{WisemanGambetta2008,Daley2014}.

On a device, reset usually prepares the ground state $\ket0$. We reset to a readout eigenstate instead, which amounts to an ordinary reset followed by a rotation. Such a state exerts an offset of the same size as a retained qubit, and its record has the same likelihood on a prescribed history (Sec.~\ref{sec:setup}). A qubit in $\ket0$ has neither property: it exerts no mean offset on an arriving fermion, and along the tilted axis its outcome probabilities are the same on an empty and on an occupied site. Our conclusions should therefore not be carried over to reset to $\ket0$, for which Appendix~\ref{app:extent_checks} gives one example.

\begin{table}[b]
\centering\footnotesize
\caption{Protocols. Each applied potential acts on site $i$ from its first readout onward. Besides the outcomes $s_i$ and the readout schedule, the observer knows the listed signs. Here $g_i$ is the register of Sec.~\ref{sec:protocols}, and $\xi_i$ and $\zeta_i$ are fair random signs, redrawn at every readout and drawn once, respectively.}
\label{tab:protocols}
\begin{tabular*}{\columnwidth}{@{\extracolsep{\fill}}llll@{}}\toprule
Protocol & Prepared state & Applied potential & Known \\\midrule
Retention & $\ket{m_{s_i}}$ & --- & --- \\
Eigenstate reset & $\ket{m_-}$ & --- & --- \\
Random-sign reset & $\ket{m_{\xi_i}}$ & --- & $\xi_i$ \\\addlinespace[0.3em]
Cancellation & $\ket{m_{s_i}}$ & $-s_ic_0n_i$ & from $s_i$ \\
Writing & $\ket{m_-}$ & $(g_i+1)c_0n_i$ & from $s_i$ \\
Static field & any of the three & $(\zeta_i+1)c_0n_i$ & $\zeta_i$ \\
\bottomrule\end{tabular*}
\end{table}

Two further protocols add a classical site potential. \emph{Cancellation} opposes the offset after retention. \emph{Writing} restores it after eigenstate reset. Let $s_{i,j}$ be the reset chain's outcome at the $j$th readout of site $i$. The writing register starts at $g_{i,1}=s_{i,1}$ and updates as $g_{i,j}=-g_{i,j-1}s_{i,j}$ for $j\ge2$. It changes sign only when the qubit has flipped from $\ket{m_-}$ to $\ket{m_+}$. It thus tracks the sign a retained qubit would have for the same sequence of flips. We write $g_i$ and $s_i$ for the latest values at site $i$.

Finally, a \emph{static field} applies the potential $(\zeta_i+1)c_0n_i$ with a fair random sign $\zeta_i$ that is drawn once per site and used from the first readout onward. It involves no outcomes, so it can be applied unchanged under all three preparations. With eigenstate reset it gives net offsets $\zeta_ic_0$ as large as those of retention. The observer always knows the readout schedule and every applied field.

\subsection{Explained variance}\label{sec:estimation}
Let $\rho_r(t)$ be the conditional state given the record $r$ up to time $t$, including logged signs and applied fields, with conditional mean charge $m_r=\Tr(\rho_rN_A)$, and let $\bar\rho$ be its average over records. At fixed time, the law of total variance gives
\begin{equation}
 \begin{aligned}
 E&=\V+I,\qquad E=\Var_{\bar\rho}(N_A),\\
 \V&=\mathbb E_r[\Var_{\rho_r}(N_A)],\qquad I=\Var_r(m_r).
 \end{aligned}
 \label{eq:variance}
\end{equation}
Without the record, the mean squared error of the best prediction of $N_A$ is $E$; with the record it is $\V$. The record therefore explains a variance $I$, or a fraction $f=I/E$ of the total. In monitored circuits with a conserved charge, $\V$ also probes entanglement~\cite{Poyhonen2024}. Because the protocols change the charge motion itself, $I$ can grow through a broader charge distribution or through a smaller error, and we always report $E$ and $\V$ separately. Unless stated otherwise, quantities are averages over $t\in[100,200]$, $f$ is the ratio of the averaged $I$ and $E$, and brackets give $95\%$ bootstrap intervals (Appendix~\ref{app:methods}).

The protocols also differ in their outcome-averaged dynamics. Averaged over outcomes, retention dephases the measured qubit. Random-sign reset, averaged also over its preparation signs, replaces the qubit with the maximally mixed state. Both maps are unital, that is, they leave the maximally mixed state unchanged. The maximally mixed half-filled state is therefore stationary, as in local dephasing~\cite{Poletti2012}. In that state
\begin{equation}
 E_\infty=\frac{L^2}{16(L-1)},
 \label{eq:Einf}
\end{equation}
or $0.45$ at six sites. Eigenstate reset is not unital. It can drive a system toward a state set by the preparation~\cite{Scarani2002,Roy2020} and, in suitable settings, cool it~\cite{Mi2024,Lloyd2025}. Random-sign reset is thus a useful intermediate case: it discards the outcome as eigenstate reset does, but it is unital as retention is.

\section{Equal records, unequal predictions}\label{sec:setup}

\subsection{Equal records on a prescribed history}\label{sec:matching}
Suppose first that the occupation of a site follows a prescribed history $n(t)$ that the detector cannot influence. Between two readouts the qubit evolves under a $2\times2$ unitary $U_j[n]$, and unitarity alone implies
\begin{equation}
 |(U_j)_{-+}|^2=|(U_j)_{+-}|^2\equiv u_j[n].
 \label{eq:unitary}
\end{equation}
Both prepared signs therefore flip with the same probability. Let $a_{j-1}$ be the sign prepared after readout $j-1$, and let $b_j=(1-s_ja_{j-1})/2$ record whether outcome $j$ differs from it. This \emph{relative flip} obeys
\begin{equation}
 P\big(b_j\mid n(\cdot),\{t_k\},a_{j-1}\big)=u_j[n]^{b_j}\big(1-u_j[n]\big)^{1-b_j},
 \label{eq:bit}
\end{equation}
whatever $a_{j-1}$ was. The recoding from outcomes to relative flips can be inverted for all three preparations if the first outcome is kept and the random signs are logged. The three preparations therefore produce records of identical likelihood for every prescribed history and schedule, much as syndrome extraction without ancilla reset can be handled by classical frame tracking~\cite{Geher2025}. The argument extends to unital noise that acts equally on all preparations (Appendix~\ref{app:matching}).

\begin{figure}[t]
\centering
\includegraphics{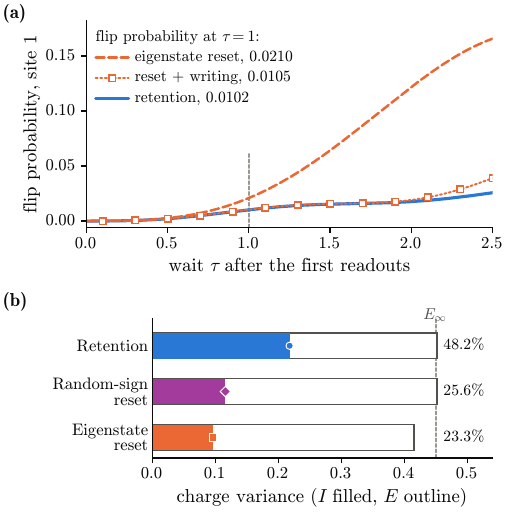}
\caption{Hopping breaks the equality of records.
(a)~One fermion on two sites with hopping $v$ at strong coupling. Outcomes $(+,-)$ at $t=0.2$ leave the same fermion state in all three cases, but detector signs $(+,-)$ after retention and $(-,-)$ after reset. The curves give the probability that the qubit on site~1 has flipped after a further wait $\tau$. Writing adds the potential $2c_0n_1$ after reset.
(b)~Six-site dimerized chain at strong coupling, averaged over $t\in[100,200]$ ($4{,}096$ paired histories). Outlines show the ensemble variance $E$, filled parts the explained variance $I$, and the remainder the prediction error $\V$. Labels give $f=I/E$. The dashed line marks $E_\infty$. Intervals are smaller than the symbols.
We used AI to refine the plot formatting.}
\label{fig:setup}
\end{figure}

\subsection{Hopping breaks the equality}\label{sec:gap}
Equal probabilities on every prescribed history do not carry over to hopping fermions. Hopping superposes many histories, and the state of the detector sets their relative phases through the energy offset. The simplest example has one fermion on two sites, starting from a particle on site~1 [Fig.~\ref{fig:setup}(a)]. After outcomes $(+,-)$, retention and eigenstate reset share the same fermion state but leave detector signs $(+,-)$ and $(-,-)$. With equal signs, the fermion hops resonantly to site~2 and leaves site~1 empty, where the qubit can flip. With opposite signs, the hop is detuned by $2c_0$. After a wait $\tau=1$, the qubit on site~1 has flipped with probability $0.0210$ after reset but only $0.0102$ after retention. Writing the offset back after reset brings the probability to $0.0105$.

The same effect is large in the chain [Fig.~\ref{fig:setup}(b)]. At six sites and strong coupling, the record explains $48.2\%$ of the charge variance under retention and $23.3\%$ under eigenstate reset. Eigenstate reset narrows the charge distribution ($E=0.415$ against $0.452$) but leaves a larger prediction error ($\V=0.319$ against $0.234$). The difference is not simply one between unital and non-unital protocols. Random-sign reset is unital and has the same $E$ as retention, yet it explains only $25.6\%$. Its offsets are as large as those of retention, but they are redrawn at every readout. This suggests that an offset must last to be useful, a point to which we return in Sec.~\ref{sec:branch}.

If the three preparations report equally well on any given history, what makes their predictions differ?

\section{Result 1: the energy offset accounts for most of the gap}\label{sec:results}

\subsection{Cancelling and writing the offset}\label{sec:interventions}
The natural candidate is the offset $ac_0$, because it is the only immediate effect of the prepared sign on a hopping fermion and the origin of the Zeno valve~\cite{Doggen2023,Doggen2024}. We test it in both directions. Let $\mathcal M(t)$ be the set of sites that have been read at least once. Cancellation removes the offset from the retained chain by applying
\begin{equation}
 H_{\mathrm{add,cancel}}=-c_0\sum_{i\in\mathcal M(t)}s_in_i,
 \label{eq:cancel}
\end{equation}
with $s_i$ the latest outcome. All measured qubits are still kept. Real-time feedback of this kind has been used to undo the effect of a noisy ancilla on a cavity qubit~\cite{Goldblatt2024}. Writing adds the offset to the reset chain,
\begin{equation}
 H_{\mathrm{add,write}}=c_0\sum_{i\in\mathcal M(t)}(g_i+1)n_i,
 \label{eq:write}
\end{equation}
so that the net offset right after a readout is $g_ic_0$ instead of $-c_0$. Equations~\eqref{eq:cancel} and~\eqref{eq:write} give only the terms added to Eq.~\eqref{eq:H}.

\begin{figure*}[t]
\centering
\includegraphics{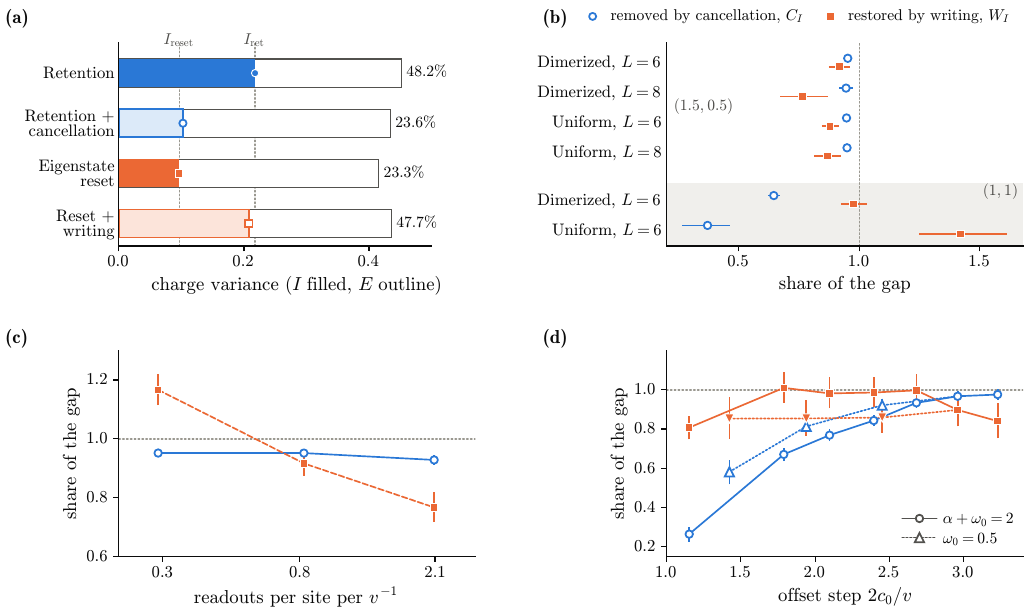}
\caption{Cancelling and writing the energy offset.
(a)~Six-site dimerized chain at strong coupling ($4{,}096$ paired histories). Outlines show $E$ and filled parts $I$; labels give $f$. Dotted lines mark $I$ for eigenstate reset ($I_{\rm reset}$) and retention ($\Iret$).
(b)~Share of the gap $D_I=\Iret-I_{\rm reset}$ removed by cancellation ($C_I$, circles) and restored by writing ($W_I$, squares) at strong coupling and, shaded, at $(\alpha,\omega_0)=(1,1)$.
(c)~The same shares against the realized readout rate, on a logarithmic axis, in the six-site dimerized chain at strong coupling. Lines guide the eye.
(d)~The same shares in the six-site dimerized chain against the energy step $2c_0$, along $\alpha+\omega_0=2$ (circles and squares) and at fixed $\omega_0=0.5$ (triangles), with colors as in (b) ($1{,}024$ paired histories per point).
Averages over $t\in[100,200]$ with $95\%$ bootstrap intervals that resample paired histories. Values are in Tables~\ref{tab:responses} and~\ref{tab:coupling}.
We used AI to refine the plot formatting.}
\label{fig:offset}
\end{figure*}

Both fields act on the offset as it is just after a readout. On an empty site the qubit precesses, and the match degrades. A fermion that returns after an empty wait $\tau$ meets a mean energy shift $\alpha\langle\sigma^x_i(\tau)\rangle=a_ic_0\cos\omega_0\tau$ rather than $a_ic_0$. The limit of slow precession is a useful reference. At $\omega_0=0$ the last term of Eq.~\eqref{eq:rotated} vanishes, and every prepared sign is permanent. Writing then reproduces retention exactly. The cancelled and the reset chain both hop freely once every site has been read, and can differ only through what happened before. The relative flips vanish as well, however, so the later record carries no information. This limit is therefore not the regime of interest. The question is how much of this simple picture survives at $\omega_0=0.5$, where qubits on empty sites do precess and flip.

For writing, the residual can be found exactly, with hopping included (Appendix~\ref{app:frame}). On a site already read, the full on-site term is $H_{\mathrm{write},i}=H_{q,i}+(g_i+1)c_0n_i$. We compare it with the retained term $\widetilde H_{\mathrm{ret},i}$ in a frame that exchanges $\ket{m_+}$ and $\ket{m_-}$ whenever the retained sign is positive. In this frame each readout leaves the qubit in $\ket{m_-}$, and the register follows the writing rule. With $d=\omega_0^2/(2\Omega)$ and $P_{+,i}=(\mathbf1+Z'_i)/2$, the difference at a common register value $g_i$ is
\begin{equation}
 \begin{split}
 H_{\mathrm{write},i}-\widetilde H_{\mathrm{ret},i}
   ={}&2(1+g_i)(d+c_0n_i)P_{+,i}\\
     &-(1+g_i)d\,\mathbf1 .
 \end{split}
 \label{eq:frame}
\end{equation}
The last term is a global phase. The first annihilates the freshly prepared $\ket{m_-}$ and acts only after an empty interval has populated $\ket{m_+}$. After an empty wait $\tau$ on a site with $g_i=+1$, the mean shift is $c_0\cos\omega_0\tau$ under retention but $c_0(2-\cos\omega_0\tau)$ under writing. Precession weakens the barrier in one case and strengthens it in the other.

\subsection{How much of the gap the offset explains}\label{sec:extent}
The subscripts $\mathrm{ret}$ and $\mathrm{reset}$ denote retention and fixed $\ket{m_-}$ reset, both without an applied field. We measure both interventions in units of the gap $D_I=\Iret-I_{\rm reset}$,
\begin{equation}
 C_I=\frac{\Iret-I_{\rm cancel}}{D_I},\qquad W_I=\frac{I_{\rm write}-I_{\rm reset}}{D_I}.
 \label{eq:responses}
\end{equation}
A value of one means that cancellation removes the whole gap or that writing restores it. The two shares need not add to one or stay below one, because each field also changes later hops and outcomes.

In the six-site dimerized chain, cancellation removes $95.2\%$ of the gap and writing restores $91.7\%$ [Fig.~\ref{fig:offset}(a)]. A classical site potential alone thus moves the chain almost all the way from one protocol to the other. The cancelled chain still keeps every measured qubit, yet it explains hardly more of the variance than the reset chain does ($23.6\%$ against $23.3\%$). The same holds at six and eight sites and for dimerized and uniform hopping [Fig.~\ref{fig:offset}(b)]. Across these four settings, cancellation removes $94.5$--$95.2\%$ and writing restores $76.5$--$91.7\%$. If the gap is measured in the fraction $f$ instead of $I$, both shares are closer to one, $98.6$--$101.7\%$ and $90.8$--$99.5\%$ (Table~\ref{tab:responses}).

Writing falls short because it narrows the charge distribution, not because it predicts worse. In all four settings the prediction error $\V$ is slightly \emph{lower} with writing than with retention, but $E$ is lower by more. The effect is largest in the eight-site dimerized chain, where $\V$ is lower by $0.008\,[0.004,0.013]$ and $E$ by $0.053\,[0.031,0.074]$. This chain has the smallest share $W_I=76.5\%$, although its written record predicts the charge at least as well as the retained one.

The two shares respond differently to the readout rate [Fig.~\ref{fig:offset}(c)]. As the rate varies sevenfold, from $0.29$ to $2.09$ readouts per site per unit time, cancellation removes $95.2$, $95.2$, and $92.8\%$ of the gap. The restored share falls from $117$ to $92$ to $77\%$. The trend comes from the prediction error. Compared with retention, writing lowers $\V$ by $0.040$ at the lowest rate and raises it by $0.005$ at the highest. This is what Eq.~\eqref{eq:frame} suggests: longer waits on empty sites strengthen the written barrier.

How strong must the coupling be? We varied $(\alpha,\omega_0)$ in an independent scan of the six-site dimerized chain [Fig.~\ref{fig:offset}(d) and Table~\ref{tab:coupling}]. Along the line $\alpha+\omega_0=2$, the share removed by cancellation rises steadily, from $26\%$ at $(0.75,1.25)$ to $67\%$ at $(1,1)$, $93\%$ at $(1.375,0.625)$, and $98\%$ at $(1.625,0.375)$. Our strong-coupling setting is therefore not a special point. Along this line the offset grows while the precession on empty sites slows down. A second line at fixed $\omega_0=0.5$ separates the two effects. There the share rises from $58\%$ at $\alpha=0.75$ to $81\%$ at $\alpha=1$ and $92\%$ at $\alpha=1.25$, and at equal offset it is higher than on the first line at all three points. Cancellation thus works better for a larger offset and for slower precession. The mismatch that builds up on empty sites between readouts cannot be the only reason, because at strong coupling the share hardly changes with the readout rate (Appendix~\ref{app:twosite}). Writing responds in the opposite way. At equal offset, faster precession makes it restore more, a change that is resolved at the two larger offsets. This is again what Eq.~\eqref{eq:frame} suggests.

Part of the decline at weaker coupling lies in the gap itself, which has two parts,
\begin{equation}
 D_I=E_{\rm ret}(f_{\rm ret}-f_{\rm reset})+f_{\rm reset}(E_{\rm ret}-E_{\rm reset}).
 \label{eq:gapsplit}
\end{equation}
The first is a gap in the explained fraction. The second arises because eigenstate reset, which is not unital, narrows the charge distribution. In the four strong-coupling settings, the first part makes up $87$--$93\%$ of $D_I$. At $(1,1)$ it makes up $78\%$ in the dimerized chain and only $38\%$ in the uniform one. In that uniform chain, cancellation removes only $37\%$ of the gap in $I$ but $72\%$ of the gap in $f$. We therefore limit the claim to strong coupling, where the offset accounts for nearly all of what retention gains over eigenstate reset.

Does the written field need the true record? Three comparisons suggest that it largely does not. Drawing a fresh random sign at the first readout and at every later flip, instead of following the register, still restores $86\%$ of the gap (Appendix~\ref{app:extent_checks}). A field copied from an independent reset-and-write chain, whose changes are not tied to the flips of the observed chain, restores $53\%$. Even the static field of Sec.~\ref{sec:protocols}, which uses no outcomes, recovers $101\%$ at six sites and $86\%$ at eight, partly by sorting the charge (Sec.~\ref{sec:controls}). Random-sign reset, by contrast, redraws the sign at every readout and gains only $16\%$. What helps is thus an offset that lasts, not the measured sign. Writing therefore shows that a lasting detuning is enough to recover the gap. The evidence that the detector's own offset produces the gap under retention is the cancellation test.

\section{Result 2: the offset preserves charge differences}\label{sec:branch}
The interventions show that the offset matters, but not how. An offset could make later outcomes more informative, or it could hold the charge in place so that earlier information stays valid. To separate the two, we compare continuations that start from the same fermion state, and we also switch off all later readouts.

We copy retained six-site trajectories at strong coupling at ten branch times and read every qubit of each copy once. This fixes a common fermion state and a common set of detector signs. We then keep the qubits, reset all of them once to $\ket{m_-}$, give each a random sign once, or keep them and apply cancellation from then on. In one set of continuations, later readouts proceed at the usual rate and always retain the qubit, so the arms differ only in their starting signs and in the cancelling field. In a second set, nothing more is read, although the detectors stay coupled. Appendix~\ref{app:replicas} gives the ensemble sizes.

\begin{figure}[t]
\centering
\includegraphics{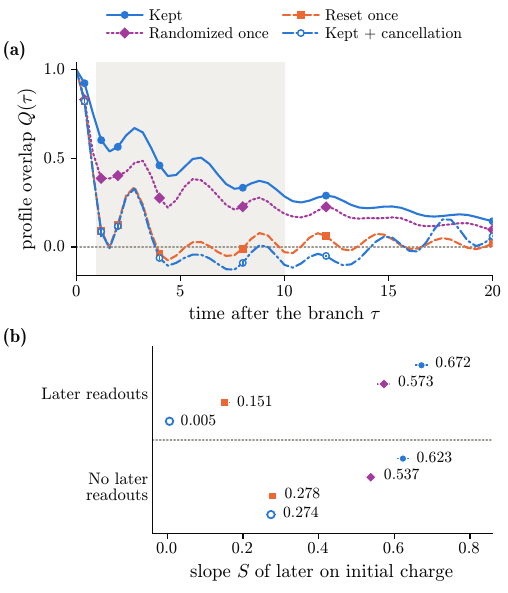}
\caption{Persistence of charge differences from a common fermion state ($L=6$, dimerized, strong coupling).
(a)~Overlap $Q(\tau)$ of the density profile with its initial form, Eq.~\eqref{eq:overlap}, with later readouts. All arms start from the same fermion states and differ in what is done to the qubits at $\tau=0$. The shaded window $[1,10]$ is used for averages.
(b)~Slope $S$ of the later on the initial half-chain charge, Eq.~\eqref{eq:slope}, for the same four arms, with and without later readouts. Colors and symbols as in (a). Detectors stay coupled in all cases. Intervals ($95\%$) resample complete parent trajectories.
We used AI to refine the plot formatting.}
\label{fig:branch}
\end{figure}

We first follow the density profile. With $\delta n_{\beta i}=\langle n_i\rangle_\beta-1/2$ for branch $\beta=(p,\ell)$ (parent trajectory $p$, branch time index $\ell$) and an overbar for the average over later outcomes, the overlap
\begin{equation}
 Q(\tau)=\frac{\sum_{\beta,i}\delta n_{\beta i}(0)\,\overline{\delta n}_{\beta i}(\tau)}{\sum_{\beta,i}\delta n_{\beta i}(0)^2}
 \label{eq:overlap}
\end{equation}
starts at one and vanishes when the profile no longer resembles the initial one. Kept qubits hold the profile: $Q$ averages $0.457$ over $\tau\in[1,10]$ [Fig.~\ref{fig:branch}(a)]. A single reset releases it, with a mean of $0.048$. Random signs, which at first detune about half of the bonds, give $0.318$. With the offset cancelled, the mean overlap is $0.001\,[-0.003,0.005]$ even though all qubits are kept. The retained state thus preserves the profile only while its offset is present, which links this test to Result~1.

How much of an initial difference in half-chain charge survives? Let $x_{p\ell}$ be the conditional mean of $N_A$ at the $\ell$th branch time of parent $p$ and $y_{p\ell}(\tau)$ its later value averaged over outcomes. The regression slope
\begin{equation}
 S=\frac{\langle\operatorname{Cov}_p[x_{p\ell},y_{p\ell}(\tau)]\rangle_{\ell,\tau}}{\langle\Var_p(x_{p\ell})\rangle_\ell}
 \label{eq:slope}
\end{equation}
is one if a difference of one particle persists in full. With later readouts, $S=0.672$ for kept qubits and $0.151$ after a single reset [Fig.~\ref{fig:branch}(b)]. Without any later readout, the slopes are $0.623$ and $0.278$, a difference of $0.345\,[0.329,0.360]$. Randomizing the signs once at the branch still detunes roughly half the bonds and keeps most of this persistence ($S=0.573$ with later readouts and $0.537$ without), echoing Result~1. The prepared state of the detector therefore controls how long charge differences last even when no new information is collected. This effect rests on the offset. If the offset is cancelled, kept qubits do no better than qubits that are reset: $S$ is $0.005\,[-0.004,0.015]$ with later readouts and $0.274\,[0.262,0.286]$ without. Later readouts thus lower the slope when no offset protects the charge. They may dephase the coherent return of charge in a short chain, but we have not tested this separately. Long-lived autocorrelations are also known from monitored fermions in a random potential~\cite{Szyniszewski2023}; here the detectors themselves supply the potential.

Preserving charge is not the same as reporting it well. Later outcomes are, if anything, slightly less informative when the qubits are kept. They resolve $23.4\%$ of the variance that remains after the branch, against $26.3\%$ after a single reset, a difference of $2.9\,[2.3,3.4]$ percentage points. The advantage of the kept qubits thus comes from differences that were already known at the branch and then persist.

These tests concern a single change of preparation. In all continuations with later readouts, the qubits are retained after the branch. The tests establish persistence as a mechanism, but they do not measure how much of the gap between protocols that are repeated throughout is due to it. They also use one six-site chain, one coupling, and one readout rate, with averages up to $\tau=10$.

\begin{figure*}[t]
\centering
\includegraphics{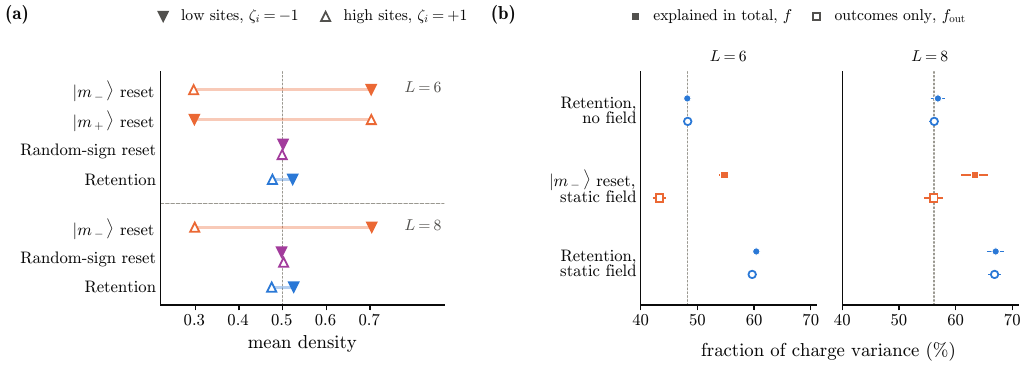}
\caption{A known static field: sorting and the origin of the prediction (dimerized chains, strong coupling, $t\in[100,200]$).
(a)~Mean density on low sites ($\zeta_i=-1$) and high sites ($\zeta_i=+1$) in the static field for each preparation after readout. For $\ket{m_+}$ reset the potential is $(\zeta_i-1)c_0n_i$, which has the same step height. Intervals on the density contrast are at most $\pm0.015$ (Table~\ref{tab:static_prep}).
(b)~Explained fraction $f$ (filled) and outcome fraction $\fout$ (open) at six and eight sites. The dotted lines mark $\fout$ for retention without a field. Intervals ($95\%$) resample whole histories for $f$ and whole control settings for $\fout$.
We used AI to refine the plot formatting.}
\label{fig:static}
\end{figure*}

\section{Result 3: better prediction can come from known controls}\label{sec:controls}

\subsection{Sorting in a known static field}\label{sec:sorting}
Result~2 concerns charge differences that outcomes revealed and the detector preserved. A protocol might also create charge differences that the observer can predict in advance, and explained variance would count them just the same. We test this with the static field $(\zeta_i+1)c_0n_i$. Its signs are random and known, and it uses no outcomes.

Under eigenstate reset, the field more than doubles the explained fraction. At six sites $f$ rises from $23.3\%$ to $54.8\%$, which exceeds the $48.2\%$ of retention without a field. At eight sites it rises from $27.0\%$ to $63.4\%$, against $56.9\%$ for retention. The reason is that charge collects on the low sites [Fig.~\ref{fig:static}(a)]. The mean density is $0.702$ on sites with $\zeta_i=-1$ and $0.296$ on sites with $\zeta_i=+1$ at six sites, and $0.704$ and $0.299$ at eight. An observer who knows the signs can therefore predict part of the charge without reading anything.

Sorting requires the fixed reset, not merely a reset. We define the density contrast as the difference between the two densities. In the same field it is $0.406$ under eigenstate reset but $0.002\,[-0.000,0.005]$ under random-sign reset at six sites, and $0.405$ and $-0.005\,[-0.010,0.001]$ at eight. Random-sign reset also discards every outcome, but it is unital, and the maximally mixed state that it leaves stationary has no contrast in any potential. Retention gives a small contrast, $0.046$ and $0.050$. The preparation, and not the potential alone, sets the direction. If the qubits are reset to $\ket{m_+}$ in a landscape of the same step height, charge collects on the \emph{high} sites instead, with densities of $0.298$ on the low sites and $0.703$ on the high ones. The reversal is exact for symmetry-related initial states (Appendix~\ref{app:static}), and we observe it numerically for our common initial state.

The likely mechanism is a form of cooling (Appendix~\ref{app:static}). For a qubit on an occupied site, $\ket{m_-}$ and $\ket{m_+}$ are the ground and excited states, separated by $\Omega$. A fermion on a high site can hop down to an empty neighbor whose qubit has precessed partly into $\ket{m_+}$. The potential step, $2c_0=2.96v$, nearly matches the excitation energy $\Omega=3.04v$, so this hop is close to resonance. Readout and reset then return the qubit to $\ket{m_-}$ and remove the energy $\Omega$, after which the return hop is off resonance. The energy balance allows this channel; we have not measured the energy that flows through it. Cooling algorithms use the same principle: they transfer energy to auxiliary qubits, which are then reset~\cite{Mi2024,Lloyd2025,Schlomer2026}. Here the reset qubit is also the charge detector, the energy comes from a known potential step, and our interest is in what the resulting pattern does to prediction.

\subsection{Known controls and measured outcomes}\label{sec:split}
To separate what was known from what was learned, let $C$ denote everything fixed independently of the outcomes: the readout schedule, the static field, and any logged preparation signs. The explained variance splits as
\begin{equation}
 I=\underbrace{\Var_C\!\left(\mathbb E[m_r\mid C]\right)}_{\Ictl}+\underbrace{\mathbb E_C\!\left[\Var(m_r\mid C)\right]}_{\Iout}.
 \label{eq:control_split}
\end{equation}
The first part is known before any outcome is read. Outcomes can resolve only the remaining variance $\Iout+\V$, and they resolve the fraction
\begin{equation}
 \fout=\frac{\Iout}{\Iout+\V},
 \label{eq:fout}
\end{equation}
formed, like $f$, from the window-averaged variances. The two fractions are related by
\begin{equation}
 f=\fout+(1-\fout)\,\Ictl/E,
 \label{eq:fidentity}
\end{equation}
so any known part raises $f$ above $\fout$.

We estimate both parts from separate ensembles of outcome replicas that share the same controls (Appendix~\ref{app:replicas}). In these ensembles, eigenstate reset in the static field has $I=0.212$ at six sites, of which known controls supply $0.072$, and $I=0.285$ at eight, of which they supply $0.067$. (The paired histories of Table~\ref{tab:static_prep} give $I=0.219$ and $0.302$.) Without a field, under retention, the known part is too small to resolve.

Figure~\ref{fig:static}(b) compares the two protocols. In the explained fraction $f$, the driven reset chain leads by $6.6$ points at both sizes ($[5.6,7.5]$ at six sites and $[3.9,9.2]$ at eight). It does not explain more variance in absolute terms: $I$ is $0.219$ against $0.218$ at six sites and $0.302$ against $0.328$ at eight. It leads in $f$ because it also narrows the charge distribution, to $E=0.399$ against $0.452$ and $0.476$ against $0.577$. In the outcome fraction $\fout$, it has no lead. At six sites it falls behind retention, with $43.3\%$ against $48.3\%$, a difference of $-5.0\,[-6.3,-3.7]$ points. At eight sites we resolve no difference, with $56.1\%$ against $56.2\%$, or $-0.1\,[-1.9,1.7]$ points. The lead in $f$ thus comes from the known controls at both sizes.

The size of the deficit in $\fout$ depends on where the chain is cut, and going from six to eight sites moves the central cut from a strong to a weak bond. We therefore repeated the comparison for the charge to the left of the neighboring bonds (Appendix~\ref{app:static}). At all six cuts, the driven reset chain leads in $f$, by $4.6$ to $7.3$ points, but not in $\fout$. Whether it falls behind in $\fout$ depends on the cut and the length. It does so at five of the six cuts.

This comparison is between a driven chain and an undriven one. With the same field on both, retention leads on both measures. It reaches $f=60.4\%$ and $\fout=59.7\%$ at six sites and $67.1\%$ and $66.9\%$ at eight. Its lead over eigenstate reset is $5.6\,[4.6,6.6]$ points in $f$ and $16.4\,[15.2,17.6]$ in $\fout$ at six sites, and $3.6\,[1.1,6.2]$ and $10.8\,[9.0,12.6]$ at eight. Known controls contribute almost nothing here, because retention hardly sorts charge. This comparison holds in our window, not in a steady state. Under retention with the field, $E$ is $4\%$ below $E_\infty$ at six sites and $10\%$ below at eight, although unital dynamics should reach $E_\infty$ if the stationary state is unique. An exact calculation for four sites shows how slow the approach is: $E$ is $9\%$ below $E_\infty$ at $t=100$ and reaches it only near $t=2000$ (Appendix~\ref{app:static}).

The field also helps random-sign reset, where $f$ rises from $25.6\%$ to $35.8\%$ at six sites and from $33.4\%$ to $45.2\%$ at eight, again without sorting. A static potential can therefore help prediction in two ways: by sorting charge, which requires a fixed reset, and by detuning hops, as the detector's own offset does.

Two limits apply. Sorting is still developing in our window: the contrast under eigenstate reset grows from $0.37$ at $t=100$ to $0.43$ at $t=200$ at both sizes. And the share of the gap $D_I$ that the static field recovers, $101\%$ at six sites and $86\,[71,103]\%$ at eight, is not bounded by one. It depends on field strength and time (Appendix~\ref{app:static}), and much of it was known beforehand. Outcomes alone recover $36\,[32,40]\%$ and $42\,[35,49]\%$.

\section{Discussion}\label{sec:discussion}
We asked whether a detector that is kept after readout helps an observer by reporting better or by acting on the system. At strong coupling the answer is mostly the second. On a given occupation history, kept and reset detectors are equally informative. In the moving chain, a kept detector detunes hops through its energy offset, the effect behind the Zeno valve~\cite{Doggen2023,Doggen2024}. Charge differences then last longer, and what has been learned stays useful. A classical field can largely undo this advantage, and a lasting classical detuning can largely reproduce it. The retained quantum state is not needed for most of it.

Reset can also make charge predictable, by a different route. In a known potential, repeated reset to a fixed state dissipates energy and sorts the charge. The explained fraction $f$ then rises above that of a chain with retained detectors and no potential. The explained variance $I$ does not, and the outcomes do not resolve a larger fraction of what is left to learn.

This has a practical consequence for comparing monitoring protocols. The accuracy with which a record predicts an observable mixes three things: how much the observable fluctuates, how much was known beforehand, and how much the outcomes add. When protocols change the dynamics or use known controls, a single score such as $f$ can rank them in a way that says little about the outcomes. We suggest reporting $E$, $\V$, and the outcome fraction $\fout$ together. The same applies to decoders and learning schemes that are scored on their final error~\cite{Dehghani2023,GarrattAltman2024,McGinley2024,Agrawal2024}.

The results also connect several lines of work. Frame tracking makes detector reset optional in circuits where known flips can be absorbed~\cite{Geher2025,Zhang2026}; a fixed hopping Hamiltonian removes that freedom, and the preparation becomes a physical barrier of the Zeno-valve type~\cite{Doggen2023,Doggen2024}. Reset-driven sorting is a relative of ancilla cooling~\cite{Mi2024,Lloyd2025,Schlomer2026} and measurement-induced steering~\cite{Roy2020}, with the difference that the reset ancilla is also the source of the record.

Repeated experiments at identical controls can bound the outcome fraction from below. One repeats a run with the same readout schedule and the same static field but independent outcomes, measures the final charge each time, and scores a separately trained predictor. The product of the difference in predictions and the difference in measured charge, minus half the squared difference in predictions, averages to a lower bound on the outcome contribution [Eq.~\eqref{eq:paired_bound}]. Short chains with mid-circuit readout and conditional phases have the required ingredients~\cite{Pino2021,Corcoles2021}.

Our numerics cover finite windows and short chains. Result~1 covers four strong-coupling settings, with the readout rate and the coupling varied only in the six-site dimerized chain. Result~2 uses one six-site setting and a single change of preparation. Result~3 uses one coupling and one rate at two lengths, and its comparison of outcome fractions changes between them. The unmodified protocols keep their gap at ten sites (Appendix~\ref{app:extent_checks}). Three extensions seem most useful: varying $\omega_0$ at fixed offset in the static field, which would test the resonance behind sorting; repeating the scans of rate and coupling at eight sites; and following the driven retained chain to later times, where the four-site calculation suggests that its small contrast decays. Longer chains would connect these effects to measurement-induced and Zeno regimes~\cite{Poboiko2023,Starchl2025}.

\begin{acknowledgments}
The numerical calculations reported in this paper were partially performed at TUBITAK ULAKBIM, High Performance and Grid Computing Center (TRUBA resources).
\end{acknowledgments}

\section*{Data Availability}
The Zenodo package~\cite{EryigitData2026} (\href{https://doi.org/10.5281/zenodo.25711590}{\mbox{10.5281/zenodo.25711590}}) contains the simulation code, analysis scripts, reduced data for individual measurement histories, and inputs for all five figures. The full trajectory arrays can be regenerated with the code or obtained from the author on request.

\section*{Conflicts of Interest}
The authors declare no conflicts of interest.

\section*{AI Use Disclosure}
Before using large language models, we had chosen qubits as local detectors to study measurement-induced heating in a fermion chain. We then used OpenAI Codex (Astra and Sol, including GPT-6.2 and GPT-6.3), Anthropic Claude (Opus~5.5 and 5.6), and Google Gemini (4~Neon) to find and summarize relevant papers and to formulate and explore about twenty research questions. We selected three of these questions for this paper.

We also used these tools to develop and test simulation and analysis code (Appendix~\ref{app:methods}), check derivations, interpret results, refine the figures, and draft, critique, and revise the manuscript. We independently rederived the relations in Sec.~\ref{sec:model} and read every cited work to verify that it supports the corresponding claims. We take full responsibility for the scientific content of this paper.

\appendix

\section{Equal likelihoods}\label{app:matching}
\subsection{General histories and unital noise}
For a prescribed history, the qubit propagator between readouts $j-1$ and $j$ is
\begin{equation}
 U_j[n]=\mathcal T\exp\!\left[-i\int_{t_{j-1}}^{t_j}H_q(n(t))\,dt\right].
\end{equation}
The rows and columns of a unitary matrix are normalized, which gives Eq.~\eqref{eq:unitary} even when the Hamiltonians at different times do not commute. All protocols start with every qubit in $\ket0$, so they share the distribution of the first outcome. Later outcomes follow from the relative flips as $s_j=s_{j-1}(-1)^{b_j}$ under retention and $s_j=a_{j-1}(-1)^{b_j}$ under reset, with $a_{j-1}=-1$ or the logged random sign. Given the first outcome and the logged signs, this map is one to one, and the product of Eq.~\eqref{eq:bit} over readouts gives equal joint likelihoods. The readout schedule does not depend on the occupation, so including it, or averaging over histories that do not depend on the detector, preserves the equality. If the random signs are not logged, the inference problem is a different one.

The symmetry between opposite flips holds for any trace-preserving unital channel $\Phi$ that acts on the qubit during an interval. With $P_\pm=\ket{m_\pm}\bra{m_\pm}$, unitality gives $\Phi(P_+)+\Phi(P_-)=\mathbf1$, and trace preservation then gives $\Tr[P_-\Phi(P_+)]=\Tr[P_+\Phi(P_-)]$. Unital dephasing therefore keeps the likelihoods equal. Amplitude damping can break the symmetry: for a Bloch map $\boldsymbol r\mapsto\Lambda\boldsymbol r+\boldsymbol d$ and readout axis $\boldsymbol m$, the two flip probabilities differ by $\boldsymbol m\cdot\boldsymbol d$.

\subsection{Writing in the detector frame}\label{app:frame}
Equation~\eqref{eq:frame} follows from a change of basis. The operator $X'_i$ exchanges $\ket{m_+}$ and $\ket{m_-}$ and commutes with the fermions. We use this basis change on sites whose latest retained sign is positive. Each readout then leaves the qubit in $\ket{m_-}$ in this frame.

Fix a site and suppress $i$. Let $s_j$ be the retained outcome at readout $j$ and $s'_j$ the corresponding outcome in the frame. At the first readout $g_1=s'_1=s_1$. For $j\ge2$ the frame uses the \emph{previous} sign,
\[
 s'_j=-g_{j-1}s_j,\qquad g_j=-g_{j-1}s'_j=s_j .
\]
Thus $s'_j=+1$ signals a flip. The writing protocol uses the same update with its own reset outcomes in place of $s'_j$. The two protocols need not produce the same sequence of flips.

The transformation sends $Z'_i$ to $-g_iZ'_i$, leaving $X'_i$, $n_i$ and the hopping unchanged. With $d=\omega_0^2/(2\Omega)$, we obtain for $H_{\mathrm{write},i}-\widetilde H_{\mathrm{ret},i}$
\begin{equation}
 \begin{split}
 &(d+c_0n_i)Z'_i+(g_i+1)c_0n_i-\big[-g_i(d+c_0n_i)Z'_i\big]\\
 &\quad=(1+g_i)\big[(d+c_0n_i)(Z'_i+\mathbf1)-d\,\mathbf1\big],
 \end{split}
\end{equation}
which is Eq.~\eqref{eq:frame}.

\subsection{Two-site example and average waits}\label{app:twosite}
Figure~\ref{fig:setup}(a) starts from $\ket{10}\otimes\ket0\otimes\ket0$ at strong coupling with hopping $v=1$ and conditions on simultaneous outcomes $(+,-)$ at $t=0.2$. The continuation is unitary, without further readouts. Writing sets $g=(+,-)$, which applies the potential $2c_0n_1$. At $\tau=2.4$ the flip probabilities are $0.0237$ (retention), $0.1596$ (reset), and $0.0337$ (writing). The written curve leaves the retained one at long waits because of the residual in Eq.~\eqref{eq:frame}.

In the simulations, the wait between readouts of a site is $\tau=k\Delta t$ with probability $q(1-q)^{k-1}$. The average of the precession factor over this distribution is
\begin{equation}
 \begin{split}
 \mathcal G(\omega)&=\sum_{k\ge1}q(1-q)^{k-1}\sin^2(\omega k\Delta t/2)\\
 &=\frac12\left[1-\operatorname{Re}\frac{qe^{i\omega\Delta t}}{1-(1-q)e^{i\omega\Delta t}}\right].
 \end{split}
 \label{eq:G}
\end{equation}
Averaged over waits, the mean shift on an empty site with $g_i=+1$ is $c_0[1-2\mathcal G(\omega_0)]$ under retention and $c_0[1+2\mathcal G(\omega_0)]$ under writing. At strong coupling these are $0.74\,c_0$ and $1.26\,c_0$ for $p_x=0.9$. At $(1,1)$ they are $0.40\,c_0$ and $1.60\,c_0$. The mismatch that cancellation leaves on frozen empty sites, $2c_0\mathcal G(\omega_0)$, falls from $0.76\,c_0$ at $p_x=0.3$ to $0.04\,c_0$ at $p_x=2.7$, while $C_I$ hardly changes (and $C_f$ stays in $0.976$--$0.986$). At low readout rates, hopping interrupts empty waits on timescale $v^{-1}$, so this frozen-site mismatch does not set how much cancellation removes at strong coupling.

\section{Numerical methods}\label{app:methods}
\subsection{Propagation}
The half-filled sector of fermions and qubits has dimension $\binom{L}{L/2}2^L$. We evolve pure states of the joint system~\cite{Daley2014}, alternating $e^{-iH\Delta t}$ with independent readout attempts on each site and outcomes drawn from the Born rule. Krylov~\cite{HochbruckLubich1997} and Chebyshev~\cite{TalEzerKosloff1984} propagators agree to $8\times10^{-14}$ for matched seeds at six and eight sites. For protocols whose applied fields do not depend on the outcomes, the averaged state can also be propagated directly by applying after each step the channels
\begin{equation}
 \mathcal D_i(\rho)=(1-q)\rho+q\sum_{s,a}M_{i,s,a}\,\rho\,M_{i,s,a}^\dagger,
 \label{eq:channel}
\end{equation}
where $M_{i,s,a}=\sqrt{p(a|s)}\,\ket{m_a}\bra{m_s}$ projects qubit $i$ onto outcome $s$ and prepares the sign $a$. Retention has $p(a|s)=\delta_{as}$, eigenstate reset $p(a|s)=\delta_{a,-}$, and random-sign reset $p(a|s)=1/2$. This gives exact values of $E$ for comparison.

\subsection{Estimators and intervals}
At each stored time we estimate $I$ from the unbiased sample variance of $m_r$ over histories and $\V$ from the mean conditional variance. We then average over the inclusive window $[100,200]$, sampled at spacing $0.4$ at six sites and $1$ at longer chains, and form $E=\V+I$ and $f=I/E$ from the averages.

Compared arms share seeds, and hence readout attempts and the random numbers that select outcomes. Percentile bootstrap intervals~\cite{Efron1993} resample whole histories jointly across arms and recompute all ratios, with $10{,}000$ draws unless stated otherwise. They are pointwise and not adjusted for multiple comparisons.

\subsection{AI assistance and numerical checks}
Claude, Codex, and Gemini assisted with writing and debugging the simulation and analysis code. Claude and Codex also helped recompute estimates and bootstrap intervals from stored trajectories. We tested the simulations by comparing Krylov and Chebyshev propagation for identical seeds and by comparing sampled values of $E$ with exact results from Eq.~\eqref{eq:channel}. We used Matplotlib to draw the schematic in Fig.~\ref{fig:model} and plot the calculated quantities in Figs.~\ref{fig:setup}--\ref{fig:static}, with language model assistance in refining their presentation.

\section{Intervention estimates and further checks}\label{app:extent_checks}
Table~\ref{tab:responses} lists all estimates behind Fig.~\ref{fig:offset}, together with the analogous shares $C_f$ and $W_f$ for $f$ and the split of the writing shortfall into contributions from $E$ and $\V$. The gaps $D_f$ are, in the order of the table, $0.250$, $0.299$, $0.164$, $0.198$, $0.110$, $0.021$, $0.213$, and $0.199$. The small gap of the uniform chain at $(1,1)$ makes $W_f=3.64$ sensitive to normalization.

\begin{table*}[t]
\centering\footnotesize
\caption{Cancellation and writing.
Upper block: shares of the gap between retention and eigenstate reset that are removed by cancellation ($C_I$, $C_f$) or restored by writing ($W_I$, $W_f$) [Eq.~\eqref{eq:responses}]. Lower block: the gap $D_I$ and the difference between retention and writing in $I$, $E$, and $\V$. The last two rows of each block change the readout rate; all others use $p_x=0.9$. Averages over $t\in[100,200]$; brackets give $95\%$ intervals that resample paired histories.}
\label{tab:responses}
\setlength{\tabcolsep}{0pt}
\begin{tabular*}{\textwidth}{@{\extracolsep{\fill}}lllcccc@{}}\toprule
$(\alpha,\omega_0)$ & Hopping & $L$ (histories) & $C_I$ & $W_I$ & $C_f$ & $W_f$ \\\midrule
$(1.5,0.5)$ & Dimerized & $6\ (4{,}096)$ & $0.952\,[0.940,0.964]$ & $0.917\,[0.874,0.961]$ & $0.986\,[0.976,0.997]$ & $0.979\,[0.953,1.005]$ \\
$(1.5,0.5)$ & Dimerized & $8\ (768)$ & $0.945\,[0.916,0.974]$ & $0.765\,[0.672,0.868]$ & $0.996\,[0.972,1.020]$ & $0.908\,[0.855,0.966]$ \\
$(1.5,0.5)$ & Uniform & $6\ (4{,}096)$ & $0.947\,[0.939,0.956]$ & $0.878\,[0.845,0.914]$ & $1.017\,[1.008,1.027]$ & $0.995\,[0.967,1.025]$ \\
$(1.5,0.5)$ & Uniform & $8\ (1{,}536)$ & $0.949\,[0.937,0.962]$ & $0.867\,[0.813,0.924]$ & $1.016\,[1.003,1.029]$ & $0.971\,[0.927,1.016]$ \\
$(1,1)$ & Dimerized & $6\ (2{,}048)$ & $0.645\,[0.622,0.669]$ & $0.976\,[0.923,1.031]$ & $0.773\,[0.750,0.797]$ & $1.276\,[1.224,1.331]$ \\
$(1,1)$ & Uniform & $6\ (256)$ & $0.370\,[0.265,0.463]$ & $1.420\,[1.248,1.613]$ & $0.723\,[0.523,0.950]$ & $3.639\,[2.926,4.830]$ \\
$(1.5,0.5)$, $p_x=0.3$ & Dimerized & $6\ (4{,}096)$ & $0.952\,[0.940,0.963]$ & $1.166\,[1.114,1.220]$ & $0.980\,[0.969,0.991]$ & $1.288\,[1.252,1.325]$ \\
$(1.5,0.5)$, $p_x=2.7$ & Dimerized & $6\ (4{,}096)$ & $0.928\,[0.911,0.945]$ & $0.767\,[0.718,0.818]$ & $0.976\,[0.961,0.990]$ & $0.833\,[0.801,0.866]$ \\
\midrule
$(\alpha,\omega_0)$ & Hopping & $L$ (histories) & $D_I$ & $\Iret-I_{\rm write}$ & $E_{\rm ret}-E_{\rm write}$ & $V_{A,\rm ret}-V_{A,\rm write}$ \\\midrule
$(1.5,0.5)$ & Dimerized & $6\ (4{,}096)$ & $0.121\,[0.117,0.125]$ & $0.010\,[0.005,0.016]$ & $0.016\,[0.011,0.022]$ & $0.006\,[0.005,0.008]$ \\
$(1.5,0.5)$ & Dimerized & $8\ (768)$ & $0.189\,[0.172,0.205]$ & $0.044\,[0.023,0.065]$ & $0.053\,[0.031,0.074]$ & $0.008\,[0.004,0.013]$ \\
$(1.5,0.5)$ & Uniform & $6\ (4{,}096)$ & $0.085\,[0.082,0.087]$ & $0.010\,[0.007,0.013]$ & $0.030\,[0.027,0.034]$ & $0.020\,[0.018,0.021]$ \\
$(1.5,0.5)$ & Uniform & $8\ (1{,}536)$ & $0.127\,[0.122,0.133]$ & $0.017\,[0.009,0.024]$ & $0.039\,[0.031,0.047]$ & $0.022\,[0.019,0.024]$ \\
$(1,1)$ & Dimerized & $6\ (2{,}048)$ & $0.063\,[0.061,0.065]$ & $0.002\,[-0.002,0.005]$ & $0.043\,[0.039,0.047]$ & $0.041\,[0.040,0.042]$ \\
$(1,1)$ & Uniform & $6\ (256)$ & $0.025\,[0.022,0.027]$ & $-0.010\,[-0.014,-0.007]$ & $0.061\,[0.056,0.067]$ & $0.072\,[0.069,0.075]$ \\
$(1.5,0.5)$, $p_x=0.3$ & Dimerized & $6\ (4{,}096)$ & $0.105\,[0.101,0.108]$ & $-0.017\,[-0.023,-0.012]$ & $0.022\,[0.017,0.028]$ & $0.040\,[0.038,0.041]$ \\
$(1.5,0.5)$, $p_x=2.7$ & Dimerized & $6\ (4{,}096)$ & $0.094\,[0.090,0.098]$ & $0.022\,[0.017,0.027]$ & $0.017\,[0.012,0.023]$ & $-0.005\,[-0.007,-0.003]$ \\
\bottomrule\end{tabular*}
\end{table*}

\emph{Time window and cut.} At strong coupling and $p_x=0.9$, $C_I$ changes by less than $0.01$ between $[100,150]$ and $[150,200]$, and $W_I$ rises by $0.02$--$0.06$ without being resolved in any setting. In the dimerized chain, going from six to eight sites moves the half-chain cut from a strong to a weak bond. Cutting the same eight-site histories at the strong bonds after sites $3$ and $5$ gives $W_I=0.777$ and $0.770$, close to the $0.765$ of the central cut, so the type of bond does not explain the smaller eight-site share.

\emph{Readout rate.} The runs at $p_x=0.3$ and $2.7$ ($q=0.058$ and $0.417$) use the seeds of the $p_x=0.9$ runs and are resampled jointly with them. The shares do not change resolvably between the halves of the window at any rate. For eigenstate reset at $p_x=0.3$, the sampled $E=0.4013$ lies $2.5$ standard errors above the exact value $0.3995$ from Eq.~\eqref{eq:channel}. A further $8{,}192$ histories give $0.3989\pm0.0005$, consistent with a fluctuation. With the exact $E$, $C_I$ becomes $0.936$ and $W_I$ becomes $1.164$.

\begin{table*}[t]
\centering\footnotesize
\caption{Cancellation and writing against coupling ($L=6$, dimerized, $p_x=0.9$, $t\in[100,200]$).
Upper block: line $\alpha+\omega_0=2$. Lower block: $\omega_0=0.5$. The step $2c_0$ is in units of $v$. All points use the same $1{,}024$ paired seeds, which are independent of those of Table~\ref{tab:responses}. Brackets give $95\%$ intervals.}
\label{tab:coupling}
\setlength{\tabcolsep}{0pt}
\begin{tabular*}{\textwidth}{@{\extracolsep{\fill}}lcccccccc@{}}\toprule
$(\alpha,\omega_0)$ & $2c_0$ & $f_{\rm ret}$ & $f_{\rm reset}$ & $D_I$ & $C_I$ & $W_I$ & $C_f$ & $W_f$ \\\midrule
$(0.75,1.25)$ & $1.15$ & $0.232$ & $0.164$ & $0.044\,[0.042,0.046]$ & $0.264\,[0.225,0.302]$ & $0.807\,[0.747,0.869]$ & $0.354\,[0.310,0.398]$ & $1.241\,[1.158,1.327]$ \\
$(1,1)$ & $1.79$ & $0.323$ & $0.216$ & $0.063\,[0.059,0.066]$ & $0.671\,[0.637,0.704]$ & $1.010\,[0.935,1.093]$ & $0.801\,[0.766,0.837]$ & $1.325\,[1.248,1.408]$ \\
$(1.125,0.875)$ & $2.10$ & $0.365$ & $0.229$ & $0.075\,[0.071,0.079]$ & $0.769\,[0.738,0.799]$ & $0.982\,[0.906,1.065]$ & $0.873\,[0.843,0.903]$ & $1.214\,[1.149,1.286]$ \\
$(1.25,0.75)$ & $2.39$ & $0.403$ & $0.234$ & $0.088\,[0.083,0.093]$ & $0.843\,[0.815,0.873]$ & $0.986\,[0.913,1.065]$ & $0.922\,[0.895,0.949]$ & $1.148\,[1.092,1.208]$ \\
$(1.375,0.625)$ & $2.68$ & $0.443$ & $0.235$ & $0.102\,[0.096,0.108]$ & $0.934\,[0.909,0.959]$ & $0.997\,[0.921,1.082]$ & $0.986\,[0.964,1.010]$ & $1.086\,[1.036,1.140]$ \\
$(1.5,0.5)$ & $2.96$ & $0.479$ & $0.233$ & $0.118\,[0.109,0.126]$ & $0.967\,[0.943,0.992]$ & $0.897\,[0.814,0.990]$ & $1.001\,[0.981,1.022]$ & $0.967\,[0.916,1.022]$ \\
$(1.625,0.375)$ & $3.23$ & $0.490$ & $0.227$ & $0.123\,[0.113,0.132]$ & $0.976\,[0.950,1.003]$ & $0.840\,[0.753,0.935]$ & $1.000\,[0.978,1.023]$ & $0.893\,[0.840,0.948]$ \\
\addlinespace[0.35em]
$(0.75,0.5)$ & $1.42$ & $0.254$ & $0.193$ & $0.038\,[0.034,0.042]$ & $0.581\,[0.518,0.644]$ & $0.853\,[0.750,0.964]$ & $0.735\,[0.667,0.806]$ & $1.097\,[0.977,1.230]$ \\
$(1,0.5)$ & $1.94$ & $0.309$ & $0.206$ & $0.055\,[0.051,0.059]$ & $0.813\,[0.766,0.860]$ & $0.854\,[0.767,0.950]$ & $0.928\,[0.882,0.975]$ & $0.996\,[0.918,1.081]$ \\
$(1.25,0.5)$ & $2.45$ & $0.401$ & $0.220$ & $0.091\,[0.085,0.098]$ & $0.921\,[0.891,0.951]$ & $0.859\,[0.782,0.945]$ & $0.981\,[0.953,1.009]$ & $0.957\,[0.900,1.018]$ \\
\bottomrule\end{tabular*}
\end{table*}

\emph{Coupling.} Table~\ref{tab:coupling} lists the scan of Fig.~\ref{fig:offset}(d). We fixed the points, the estimators, and the criteria for reading the scan before the new runs. At $(1,1)$ and $(1.5,0.5)$ it agrees with the independent runs of Table~\ref{tab:responses}: $C_I$ differs by $0.025\,[-0.016,0.065]$ and $0.015\,[-0.011,0.043]$. To compare the two lines at equal offset, we interpolate the first line linearly in $2c_0$. On the second line, $C_I$ is higher by $0.144\,[0.077,0.211]$, $0.094\,[0.044,0.144]$, and $0.060\,[0.024,0.096]$ at $2c_0=1.42v$, $1.94v$, and $2.45v$, and $W_I$ is lower by $0.040\,[-0.078,0.155]$, $0.142\,[0.035,0.242]$, and $0.130\,[0.032,0.223]$. Neither share changes resolvably between the halves of the window at any point.

\emph{Control fields.} Both controls act on eigenstate reset in the six-site dimerized chain at strong coupling, with $4{,}096$ histories on the same seeds. The first applies $(\eta_i+1)c_0n_i$, where the fair sign $\eta_i$ is redrawn at the first readout and at every relative flip. It restores $0.856\,[0.813,0.902]$ of $D_I$ and $0.970\,[0.942,0.999]$ of $D_f$. The second applies the written field of an independent reset-and-write chain from the time when both chains have read the site. It restores $0.534\,[0.505,0.564]$ and $0.545\,[0.526,0.566]$. These controls do not separate the timing of the field changes from their number.

\emph{Ten sites.} For the protocols without applied fields we also ran $1{,}008$ paired histories of the ten-site dimerized chain at strong coupling up to $t=400$. On $[100,200]$, $f$ is $56.9\%$ under retention, $36.8\%$ under random-sign reset, and $25.3\%$ under eigenstate reset. Reset to $\ket0$, read along the same tilted axis, gives only $4.4\,[4.3,4.6]\%$. A qubit in $\ket0$ has $\langle Z'\rangle=-\cos\starang$, and precession conserves this value on an empty and on an occupied site alike, so that an outcome says nothing about a site whose occupation has not changed. The gap $D_I$ is $0.22$, $0.25$, and $0.24$ on $[100,200]$, $[200,300]$, and $[300,400]$.

\section{Branches and outcome replicas}\label{app:replicas}
\subsection{Branches from a common state}
The parents of Fig.~\ref{fig:branch} are $256$ retained trajectories. At $t=100,110,\ldots,190$ we copy each one and read every qubit of the copy with an independent random stream, which gives $2{,}560$ branch states without changing the parents. With later readouts, every branch has eight outcome replicas that use common random numbers across arms, evolved for $\tau\le20$ at spacing $0.4$. Cancellation starts at the branch and is updated at every later readout. The averages over $[1,10]$ use the $23$ stored times in that interval. Intervals resample complete parents, with all their branch times and replicas ($10{,}000$ draws for slopes, $400$ for profiles). The denominator of Eq.~\eqref{eq:slope} is $0.230$. Without later readouts, the mean overlap $Q$ is $0.406$ for kept qubits, $0.093$ after a single reset, and $0.086$ with cancellation.

To find what later records add, we split the explained variance at fixed branch time and $\tau$ into the variance of the branch means and the mean variance within a branch. The estimates are corrected for the finite number of replicas as in Eq.~\eqref{eq:replica}. Relative to a single reset, keeping the qubits raises the first part by $0.096\,[0.087,0.105]$ and lowers the second by $0.034\,[0.032,0.037]$. The second part is $0.071$ of the $0.304$ that remains after the branch when the qubits are kept, and $0.106$ of $0.402$ after a single reset. These are the $23.4\%$ and $26.3\%$ quoted in Sec.~\ref{sec:branch}.

\subsection{Replicas at fixed controls}
For Eq.~\eqref{eq:control_split} we draw $512$ control settings (schedules, site signs and any logged preparation signs), each with $R$ independent outcome replicas ($R=8$ at six sites and $4$ at eight). At fixed time and setting $c$, let $\bar m_c$ and $s_{m,c}^2$ be the sample mean and unbiased sample variance of $m_r$ over replicas. Then
\begin{equation}
 \widehat I_{\rm out}=\frac1{512}\sum_cs_{m,c}^2,\qquad
 \widehat I_{\rm ctl}=\Var_c(\bar m_c)-\frac{\widehat I_{\rm out}}{R}.
 \label{eq:replica}
\end{equation}
Both are then averaged over $[100,200]$. Intervals resample whole controls. These ensembles are separate from the paired histories used for $f$. The subtraction can give small negative values of $\widehat I_{\rm ctl}$ when the true value is near zero, but it does not enter $\fout$. The lead of static-field eigenstate reset over field-free retention also appears when $f$ is computed from the replicas alone: $5.5\,[3.8,7.1]$ points at six sites and $6.4\,[4.6,8.2]$ at eight.

\subsection{A bound that experiments can measure}
Repeat the same controls $C$ twice with independent outcomes. Let $Y_{1,2}$ be the final projective measurements of $N_A$, and let $h_{1,2}$ be predictions made from each run's own record by a predictor trained on separate data. With $\Delta Y=Y_1-Y_2$ and $\Delta h=h_1-h_2$,
\begin{align}
 B_{\rm out}&=\mathbb E\!\left[\Delta Y\,\Delta h-(\Delta h)^2/2\right]\nonumber\\
 &=\Iout-\mathbb E_C\Var(m_r-h\mid C)\le\Iout .
 \label{eq:paired_bound}
\end{align}
The two terms in the first line average to twice the conditional covariance of $Y$ and $h$ and to the conditional variance of $h$. The variance that remains at fixed controls is $\mathbb E[(\Delta Y)^2]/2=\Iout+\V$, so dividing the bound by this variance gives a lower bound on $\fout$. This extends postselection-free cross-correlation bounds~\cite{GarrattAltman2024,McGinley2024} to fixed controls and needs no simulation of the conditional state in the scoring.

\section{Static field}\label{app:static}
\subsection{Estimates at six and eight sites}
Table~\ref{tab:static_prep} compares the three preparations with and without the static field. All arms at one length share seeds and site signs. The eight-site runs were made after the six-site results were known. Before running them we fixed what would count as reproducing the six-site findings: for sorting, a contrast above $0.2$ under eigenstate reset, within $0.03$ of zero under random-sign reset, and below a quarter of the eigenstate value under retention; for a reversal of the ranking, a resolved lead of static-field eigenstate reset over field-free retention in $f$ together with a resolved deficit in $\fout$. The sorting criterion was met. The reversal criterion was not, because the difference in $\fout$ is not resolved.

After seeing this result, we repeated the comparison between static-field eigenstate reset and field-free retention for the charge to the left of other bonds, using the same histories and replicas. At six sites, the difference in $\fout$ is $-2.1\,[-3.7,-0.6]$, $-5.0\,[-6.3,-3.7]$, and $-2.5\,[-4.1,-1.0]$ points for cuts after sites $2$, $3$, and $4$. At eight sites it is $-2.5\,[-4.3,-0.8]$, $-0.1\,[-1.9,1.7]$, and $-2.5\,[-4.2,-0.8]$ points for cuts after sites $3$, $4$, and $5$. Odd-numbered cuts pass through strong bonds. The deficit is larger at strong bonds than at weak ones of the same chain and smaller at eight sites than at six. The difference in $f$ is positive and resolved at all six cuts.

For eigenstate reset, the share $(I_{\mathrm{out}}^{\mathrm{static}}-I_{\rm reset})/D_I$ compares the static-field outcome contribution (replicas) with the total field-free explained variance (paired histories). We resample histories and controls independently.

\begin{table*}[t]
\centering\footnotesize
\caption{Three preparations with and without the static field (dimerized chains, strong coupling, $t\in[100,200]$).
The contrast is the mean density on sites with $\zeta_i=-1$ minus that on sites with $\zeta_i=+1$. The columns $I$ to $f$ and the contrast use $4{,}096$ paired histories at six sites and $768$ at eight. The columns $\fout$ and $\Ictl$ use $512$ controls with eight outcome replicas each at six sites and four at eight; dashes mark arms without replicas, for which $\fout$ is not known. Brackets give $95\%$ intervals.}
\label{tab:static_prep}
\setlength{\tabcolsep}{0pt}
\begin{tabular*}{\textwidth}{@{\extracolsep{\fill}}lllccccccc@{}}\toprule
\multicolumn{3}{l}{} & \multicolumn{4}{c}{Paired histories} & \multicolumn{2}{c}{Outcome replicas} & \multicolumn{1}{c}{Paired histories}\\
\cmidrule(lr){4-7}\cmidrule(lr){8-9}\cmidrule(l){10-10}
$L$ & Preparation & Field & $I$ & $\V$ & $E$ & $f$ & $\fout$ & $\Ictl$ & Contrast \\\midrule
$6$ & Eigenstate reset & None & $0.097$ & $0.319$ & $0.415$ & $0.233\,[0.231,0.234]$ & --- & --- & $0.000\,[-0.000,0.001]$ \\
 &  & Static & $0.219$ & $0.181$ & $0.399$ & $0.548\,[0.539,0.556]$ & $0.433\,[0.421,0.445]$ & $0.072\,[0.063,0.082]$ & $0.406\,[0.400,0.412]$ \\
 & Random-sign reset & None & $0.116$ & $0.336$ & $0.452$ & $0.256\,[0.254,0.259]$ & $0.250\,[0.248,0.253]$ & $0.002\,[0.001,0.002]$ & $-0.001\,[-0.002,0.001]$ \\
 &  & Static & $0.161$ & $0.288$ & $0.449$ & $0.358\,[0.354,0.362]$ & $0.355\,[0.350,0.361]$ & $0.002\,[0.001,0.003]$ & $0.002\,[-0.000,0.005]$ \\
 & Retention & None & $0.218$ & $0.234$ & $0.452$ & $0.482\,[0.477,0.487]$ & $0.483\,[0.477,0.488]$ & $-0.001\,[-0.003,-0.000]$ & $0.001\,[-0.002,0.004]$ \\
 &  & Static & $0.262$ & $0.172$ & $0.434$ & $0.604\,[0.597,0.610]$ & $0.597\,[0.589,0.604]$ & $0.002\,[-0.001,0.004]$ & $0.046\,[0.039,0.054]$ \\[0.35em]
$8$ & Eigenstate reset & None & $0.140$ & $0.377$ & $0.517$ & $0.270\,[0.264,0.275]$ & --- & --- & $-0.001\,[-0.002,0.001]$ \\
 &  & Static & $0.302$ & $0.174$ & $0.476$ & $0.634\,[0.610,0.657]$ & $0.561\,[0.545,0.578]$ & $0.067\,[0.055,0.079]$ & $0.405\,[0.392,0.418]$ \\
 & Random-sign reset & None & $0.190$ & $0.379$ & $0.569$ & $0.334\,[0.326,0.341]$ & --- & --- & $0.000\,[-0.003,0.003]$ \\
 &  & Static & $0.257$ & $0.311$ & $0.568$ & $0.452\,[0.440,0.464]$ & --- & --- & $-0.005\,[-0.010,0.001]$ \\
 & Retention & None & $0.328$ & $0.249$ & $0.577$ & $0.569\,[0.556,0.580]$ & $0.562\,[0.553,0.571]$ & $-0.001\,[-0.006,0.004]$ & $-0.001\,[-0.007,0.006]$ \\
 &  & Static & $0.345$ & $0.169$ & $0.514$ & $0.671\,[0.655,0.685]$ & $0.669\,[0.657,0.680]$ & $0.008\,[-0.001,0.016]$ & $0.050\,[0.035,0.065]$ \\
\bottomrule\end{tabular*}
\end{table*}

At six sites, the variance of $m_r$ between the $64$ sign patterns is $0.073$ of $I=0.219$ under eigenstate reset, close to $\Ictl=0.072$, so the known part comes from the potential and not from the schedule. The field raises $f$ more when the central bond joins opposite signs. At six sites this gives $62.6\%$ against $46.0\%$ under eigenstate reset, $64.2\%$ against $56.5\%$ under retention, and $38.7\%$ against $32.9\%$ under random-sign reset. This is consistent with the potential step hindering hops across that bond. Under retention the driven chain keeps some memory of the initial state: the density on initially occupied sites is $0.516\,[0.513,0.518]$ at six sites and $0.513\,[0.508,0.518]$ at eight. 

To see whether this is a slow transient, we propagated the averaged state of a four-site dimerized chain at strong coupling and $p_x=0.9$ exactly with Eq.~\eqref{eq:channel}, for retention and all $16$ sign patterns. Averaged over the patterns, $E$ is $9.4\%$ below $E_\infty$ at $t=100$, $4.9\%$ at $t=200$, and $0.1\%$ at $t=2000$. The density contrast falls from $0.043$ at $t=100$ to $0.005$ at $t=2000$. It changes sign if all qubits start in $\ket1$ instead of $\ket0$. The contrast under retention is thus a memory of the initial qubit state and not a property of the stationary state.

\subsection{Reset sign and symmetry}
For $V=\sum_i\epsilon_i n_i$, both $H(V)=H+V$ and the readout eigenstates are real in the site and $\sigma^z$ basis with a suitable phase choice. The unitary $U_{\rm sym}$ sends $c_j$ to $(-1)^jc_j$ and acts on qubit $j$ by $i\sigma_j^y$. It reverses the hopping and $\sigma_j^{x,z}$ while preserving $n_j$, so $U_{\rm sym}H(V)U_{\rm sym}^\dagger=-H(-V)$. For complex conjugation $K$, the antiunitary $\Theta=U_{\rm sym}K$ obeys $\Theta e^{-iH(V)t}\Theta^{-1}=e^{-iH(-V)t}$. It sends $Z'$ to $-Z'$ and $\ket{m_-}\bra{m_s}$ to $\ket{m_+}\bra{m_{-s}}$ up to a phase. For symmetry-related initial states and equal schedules, $s\mapsto-s$ thus preserves outcome probabilities and charge distributions under simultaneous inversion of the reset sign and potential. Indeed, $-c_0(\zeta_i+1)n_i=c_0(\zeta'_i-1)n_i$ for $\zeta'_i=-\zeta_i$.

The simulations start both chains from $\ket0^{\otimes L}$, which the symmetry does not preserve, so their agreement is statistical. The $\ket{m_+}$ chain gives $I=0.219$, $\V=0.182$, and $E=0.401$ and recovers $1.010\,[0.941,1.078]$ of $D_I$, against $1.007$ for the $\ket{m_-}$ chain.

\subsection{Energy balance}
Under $\ket{m_-}$ reset, consider a downhill hop with $\Delta V=\epsilon_1-\epsilon_2$. Qubit~1 starts in $\ket{m_-}$ at energy $-\Omega/2$ on the occupied site. Denote the $\sigma^z$ eigenvalues on the empty site by $z_2=\pm1$ before the hop and $z_1=\pm1$ afterward. If qubit~2 ends in $\ket{m_+}$, the energy mismatch is
\begin{equation}
 \Delta V-\Omega+\frac{\omega_0}2(z_2-z_1),
 \label{eq:sorting_resonance}
\end{equation}
which vanishes at $\Delta V=\Omega$ and $\Omega\pm\omega_0$. At strong coupling $\Omega=3.04v$ and $\omega_0=0.5v$, and the applied step $2c_0=2.96v$ lies inside this band. Readout and reset of qubit~2 then remove the energy $\Omega$. The return hop, with qubit~2 now in $\ket{m_-}$, is detuned by at least $\Delta V-\omega_0=2.46v$. The process needs $\omega_0\ne0$, because otherwise the qubit on an empty site stays in $\ket{m_-}$ and the resonant hop has no amplitude. Under $\ket{m_+}$ reset the qubit supplies the energy $\Omega$ instead, and charge is driven uphill.

\subsection{Field strength and late times}
Replacing $\zeta_i$ by $\kappa\zeta_i$ changes the step to $2\kappa c_0$. In the six-site chain under eigenstate reset, the share of $D_I$ that the field recovers on $[100,200]$ is $0.61$ at $\kappa=0.75$, $1.01$ at $\kappa=1$, $1.20\,[1.12,1.27]$ at $\kappa=1.5$, and $0.82\,[0.76,0.88]$ at $\kappa=3$, where even the assisted downhill hop is far off resonance and sorting is weak. Following the $\kappa=1$ chain further, the share rises to $1.18\,[1.13,1.23]$ on $[1000,2000]$, with no resolved drift between $[1000,1500]$ and $[1500,2000]$. Full recovery at $\kappa=1$ on $[100,200]$ is thus a crossing in field strength and time, not a bound. At eight sites the share is $0.75\,[0.59,0.93]$ on $[100,150]$ and $0.98\,[0.80,1.19]$ on $[150,200]$.

\bibliography{references}
\end{document}